# Accounting for the cesarean section surge in Uruguay (2002–2024): decomposition evidence from a national birth registry[*]

José-Ignacio Antón[a], Zuleika Ferre[b] & Patricia Triunfo[b]

[a] *University of Salamanca, Salamanca, Spain*
[b] *University of the Republic, Montevideo, Uruguay*

**Abstract**

This study analyzes the determinants of the rising cesarean section rate in Uruguay over the period 2002–2024, during which this mode of delivery increased from 26.5% to 52.7% of all births—well above World Health Organization recommendations. We use administrative data from a national hospital birth registry and apply the decomposition techniques proposed by Kitagawa and Oaxaca–Blinder, which separate the role of changes in maternal composition from changes in clinical and organizational practice. The Kitagawa decomposition indicates that the marked rise in cesarean sections is driven largely by the growth of planned cesareans and labor inductions, together with the mechanical effect of prior cesarean deliveries on subsequent births. The Oaxaca–Blinder decomposition shows that more than half of the cumulative increase cannot be explained by observable maternal or pregnancy characteristics. Changes in maternal age, multiparity, and the share of mothers with a prior cesarean are the most important observable determinants of the historical increase, while rising educational attainment moderates the growth of cesarean deliveries. From a policy standpoint, we recommend targeting performance goals at the safe reduction of primary cesarean sections among nulliparous women with a single cephalic fetus at term, conducting clinical audits, and strengthening the model of care (midwifery-led support, continuous accompaniment during labor, and rational use of induction) backed by real-time information systems for timely monitoring.

## 1. Introduction

The global increase in cesarean section rates is a growing public-health concern. The procedure saves lives when performed under precise clinical indications, but its overuse raises costs,[1–3] reduces subsequent fertility[4] and carries potential short- and long-term risks for both maternal and neonatal health.[5] Much of the evidence on these health consequences is observational and may therefore be partially due to selection into mode of delivery. Quasi-experimental studies provide mixed results, with estimated effects varying across outcomes and obstetric circumstances.[6–9] According to data from 154 countries covering 94.5% of live births worldwide (2010–2018), 21.1% of deliveries were cesarean sections, with a projected rate of 28.5% by 2030.[10] These aggregate figures, however, mask stark regional disparities. Latin America and the Caribbean record the highest rates, averaging 42.8%, with faster growth in the private sector than in the public sector. Africa has the lowest average (9.2%), likely reflecting underutilization and access barriers.

[*] The authors thank Rafael Muñoz de Bustillo for his comments on an earlier version of this paper. The authors acknowledge financial support from the Spanish Ministry of Science, Innovation and Universities under research project PID2025-169886NB-I00. Corresponding author: José-Ignacio Antón (janton@usal.es). This research was approved on December 11, 2024, by the Ethics Committee of the Faculty of Economic Sciences and Administration, Universidad de la República, Uruguay.

Uruguay follows the global upward trend and exceeds regional averages. Between 2002 and 2024, hospital birth records from the Ministerio de Salud Pública (Ministry of Public Health [MSP])[11] show that the national cesarean rate nearly doubled, rising from 26.5% to 52.7%. The increase spans both public and private sectors and all regions of the country, far surpassing the range recommended by the World Health Organization (WHO).[12,13]

Earlier studies for Uruguay document that the high incidence is not fully explained by clinical indications or obstetric profiles.[14–16] Specifically, Aguirre et al.,[14] using data on births from 2009–2014, report a national cesarean rate of 42.9% higher than the 24.3% justified by WHO clinical criteria. This gap points to the influence of factors beyond demographic change: institutional organization, economic incentives, and physician and patient preferences.

This paper analyzes the determinants of the evolution of the cesarean rate in Uruguay between 2002 and 2024, distinguishing between the share of the increase attributable to observable characteristics (changes in the composition of women giving birth) and the share linked to differences in coefficients or group-specific cesarean rates (changes in clinical and organizational practice). We draw on data from the Perinatal Information System,[11] a hospital birth registry with near-universal national coverage, and apply two decomposition methods, one statistical-demographic, and the other econometric, to quantify the relative weight of each component and guide policies for the safe reduction of cesareans. To the best of our knowledge, this is the first study to explore the determinants of the sharp rise in Uruguay’s cesarean rate over recent decades.

Our results indicate that the large increase in the cesarean rate is driven substantially by the growth of planned cesareans and the mechanical effect of prior cesareans on subsequent deliveries. Roughly half of the rise is attributable to changes in observable birth characteristics, both maternal traits and institutional and organizational features. Within this component, the most important contributors are rising maternal age, the declining share of multiparous mothers, the growing proportion of women with a prior cesarean, the shift of users toward the private health sector following the system’s reform, and the greater weight of induced labor initiations. On the basis of these findings, we offer policy recommendations aimed primarily at preventing cesareans among first-time mothers and containing the growth of inductions and planned cesareans.

The remainder of the paper is organized as follows. Section 2 discusses the main determinants of cesarean sections. Section 3 describes the dataset. Section 4 presents the methods used in the analysis. Section 5 reports the main results. Section 6 discusses the key findings, and Section 7 concludes.

## 2. Causes of cesarean section: beyond clinical indications

The growth of cesarean deliveries reflects a complex interaction of clinical, institutional, demographic, and economic factors. From an obstetric perspective, Robson[17] proposes a classification based on five key variables: (i) type of pregnancy (singleton or multiple), (ii) onset of labor (spontaneous, induced, or elective cesarean), (iii) fetal presentation (cephalic, breech, or transverse), (iv) prior obstetric history (nulliparous, multiparous without prior cesarean, multiparous with prior cesarean), and (v) gestational age (term or preterm, defined as less than 37 weeks). These variables define 10 mutually exclusive groups with different cesarean delivery risks (Table 1). The classification has become an international standard for monitoring and comparing cesarean rates.[12,18] Its application to Uruguay has revealed that the high incidence of cesareans, particularly in the private sector, is not justified by the medical-obstetric characteristics of deliveries, and that the main contributing factors are prior cesareans, elective cesarean or failed induction among nulliparous women at term, and spontaneous-onset labor among nulliparous women at term.[14–16]

Turning to maternal preferences, individual choices and risk perceptions can influence the mode of delivery. Fear of pain, negative prior experiences, and perceived safety of the procedure may increase maternal requests for cesarean, especially when women feel poorly informed or lack an active role in decision-making.[19,20] Recent reviews emphasize that, even when women express preferences, these are strongly shaped by information, communication approaches, and recommendations from healthcare teams, rather than by fully autonomous decisions.[19] Studies in Latin America indicate that explicit maternal requests for cesarean delivery are infrequent and that preferences are mediated by prior experiences and by risk perceptions transmitted by clinicians.[20] In Uruguay, no surveys with validated instruments exist to assess birth experience or mode-of-delivery preferences, unlike in other countries.

Demographic shifts that delay the onset of motherhood represent an additional risk factor, as older maternal age increases the likelihood of comorbidities and, consequently, of cesarean delivery. In Uruguay, the mean age at first birth increased by approximately two years between 2016 and 2021.[21]

At the physician and hospital levels, preferences for cesarean may respond to hospital capacity constraints, defensive-medicine strategies, or rising malpractice litigation.[22–25] Hospital-level determinants also matter: midwifery-led models of care, facility capacity, type of governance (public versus private), delivery volume, and availability of neonatal intensive care all exert a significant influence on cesarean rates.[8,26,27]

Regulatory interventions and public policies play a central role as well. Clinical guidelines from health authorities provide evidence-based recommendations for managing obstetric situations linked to avoidable cesareans. Perhaps the most influential study shaping both national and international guidelines was the Term Breech Trial,[28] published in October 2000, which showed that planned cesarean section reduced neonatal risk compared with planned vaginal delivery for breech presentation at term, without increasing maternal risk. Clinical guidance subsequently shifted toward planned cesarean for term breech presentation.[29] Some evidence suggests that the influence of this trial may have spilled over to the mode of delivery for non-breech births as well.[30]

National clinical guidelines in Uruguay address the care of women during pregnancy, delivery, and the postpartum period, and the management of obstetric situations associated with avoidable cesareans.[31,32] Sexual and reproductive health policies were strengthened with the passage of Law 18,426 on sexual and reproductive health (2008) and Law 18,987 on voluntary pregnancy termination (2012), which expanded access to contraception and sex education. Law 19,167 on assisted human reproduction (2013), regulated by Decree 311/014 for low-complexity procedures and Decree 84/015 for high-complexity procedures financed through the National Resource Fund (FNR), a public institution providing universal coverage for high-cost and high-complexity treatments, also merits attention. These policies may have altered the composition of births, for instance, by increasing planned pregnancies, delaying the age at first birth, and raising the incidence of multiple pregnancies.

Payment systems constitute another relevant factor when their design favors surgical practices, as do regulations on physician working hours or performance-linked incentives.[33,34] In Uruguay, following the so-called “hundred-day strike” of 1993, a bipartite agreement between medical institutions in Montevideo and surgical-anesthesia societies established wage increases and per-procedure payments for medical and surgical acts.

Currently, for providers within the Fondo Nacional de Salud (National Health Fund, FONASA), the public pillar financing health-care benefits, only minimum salaries (medical pay scales) are regulated, allowing price competition within the sector. In general terms, private hospitals classify vaginal delivery as minor surgery and cesarean as major surgery, with differential payments for scheduled versus emergency cesareans, and the fee-for-service component outweighing the fixed salary. Considerable variability exists across private institutions; a “birth fee” that equalizes payment regardless of mode of delivery has been promoted recently to reduce cesarean incentives. Unfortunately, no publicly available data allow systematic comparison of payment differences across private hospitals. In public hospitals, the fixed-salary component unlinked to procedure fees is the main element of physician compensation.

## 3. Data

We use administrative data from the Sistema Informático Perinatal (Perinatal Information System [SIP]) for the period 2002–2024, a hospital birth registry containing detailed information on the mother, the newborn, and the pregnancy.[11] Over the study period, SIP coverage relative to universal birth certificates rose steadily from 83% to 95%, driven by regulatory promotion from the MSP and by improvements in information technology that enhanced data quality.

The main outcome variable is the occurrence of a cesarean delivery (versus vaginal delivery). In secondary analyses, we also use elective cesarean as the event of interest. This category applies when labor does not begin spontaneously and is not induced (the birth occurs by scheduled cesarean prior to the onset of labor). These cesareans may be medically indicated or requested by the woman, a distinction that, unfortunately, is not available in our data. Following common practice in the literature, we use the terms “elective” and “planned” cesareans interchangeably.

For the first decomposition, we use the Robson groups, which define non-overlapping birth segments. In the second strategy, we consider four of the five variables that determine these groups through binary specifications: no previous deliveries (reference category) versus one or more, no prior cesareans (reference category) versus one or more, multiple pregnancy, cephalic presentation (reference category) versus breech or transverse lie, and preterm birth (less than 37 weeks of gestation). We do not include type of labor onset (spontaneous, induced, or planned cesarean) as a covariate, since one of its categories deterministically predicts the outcome, creating perfect collinearity. Conceptually, labor onset cannot be treated as an exogenous determinant of mode of delivery because it mediates between clinical practice and the outcome. Including it would overstate the composition-explained share by capturing what is actually medical practice, predicting the outcome by construction.

In supplementary analyses, we perform the same decomposition to study the determinants of planned cesareans (versus all other deliveries), and as a robustness check, we exclude planned cesareans and examine the incidence of emergency (unplanned) cesareans, controlling for spontaneous versus induced onset of labor.

We also include a set of medical-obstetric variables that, according to the literature, may affect the probability of cesarean and are not captured by the Robson groups: placenta previa, placental abruption, and hypertensive disorders of pregnancy (hypertension, preeclampsia, eclampsia).

The system does not record whether the cesarean was requested by the woman, nor does it include indicators of maternal preferences, which precludes analysis of this decision-making component. We do, however, include socioeconomic variables that prior literature identifies as influencing the probability of cesarean: maternal age, marital status, and education.[30,34,35] A recent study of Argentina, Thailand, Vietnam, and Burkina Faso finds that women with higher education, urban residence, and formal employment were more likely to express a stated preference for cesarean delivery.[36]

Regarding healthcare organization, Uruguay’s health system has been organized under the Sistema Nacional Integrado de Salud (National Integrated Health System, SNIS) since 2007. It remains segmented into two main provision subsectors: public (Administración de los Servicios de Salud del Estado, the State Health Services Administration [ASSE]) and private (Instituciones de Asistencia Médica Colectiva, Collective Medical Care Institutions [IAMCs] and Private Insurers), alongside Military and Police Health Services that operate independently. SNIS financing is channeled primarily through FONASA, funded by mandatory contributions from workers, retirees, employers, and the state, collected by the Banco de Previsión Social (Social Security Bank [BPS]) and managed by the Junta Nacional de Salud (National Health Board, JUNASA). Each comprehensive provider (public or private) receives a risk-adjusted (sex-age) per-capita premium, supplemented by incentives for meeting performance targets. FONASA beneficiaries must choose a provider; in the absence of a choice, they are assigned to the public provider. Non-FONASA ASSE enrollees are covered by the national budget. Currently, nearly three quarters of the population is affiliated through FONASA, with the remainder covered by out-of-pocket payments, ASSE beneficiaries receiving free care, or users of Military or Police Health Services.[37] Among FONASA users, 80% receive care in IAMCs and the remaining 20% in ASSE.

Following the reform, real per-capita public health expenditure increased, narrowing the gap with the private sector, though differences persist and the public sector is still perceived as lower quality. Remuneration systems and work arrangements differ across subsectors and regions, particularly between the capital and the rest of the country. We therefore include in the analysis a variable indicating whether the hospital is public, as well as the department in which the facility is located.

After dropping observations with missing values on the variables of interest and restricting the sample to pregnancies of 22 to 42 weeks of gestation, viable births (above 500 g), and mothers aged 15 to 49, the analytical sample comprises 629,789 births between 2002 and 2024. These restrictions explain the differences between the cesarean incidence figures reported in the descriptive analysis and those from the econometric analysis.

## 4. Methods

For a first exploratory analysis based on Robson groups (mutually exclusive categories), we use the decomposition proposed by Kitagawa.[38] Under this approach, the overall cesarean rate in year t ($\overline{C}_t$), the share of births delivered by cesarean sections, can be expressed as the weighted sum of group-specific cesarean rates:

$$\overline{C}_t = \sum_{g=1}^{10} w_t^g \overline{C}_t^g, \tag{1}$$

where $\overline{C}_t^g$ and $w_t^g$ denote the cesarean rate and the share of total births of group *g* in year *i*, respectively. The difference in overall cesarean rates between 2002 and 2024 can then be decomposed as:

$$\overline{C}_{2024} - \overline{C}_{2002} = \Delta\overline{C} = \sum_{g=1}^{10} \Delta\overline{C}^g = \sum_{g=1}^{10} \left( \Delta\overline{C}_{\text{rates}}^g + \Delta\overline{C}_{\text{composition}}^g \right), \tag{2}$$

Where $\Delta\overline{C}_{\text{rates}}^g$ and $\Delta\overline{C}_{\text{composition}}^g$ represent the contribution of group *g* to the total change through changes in group-specific cesarean rates and through changes in the composition of births, respectively. These terms are defined as:

$$\begin{aligned} \Delta\overline{C}_{\text{rates}}^g &= \left( \overline{C}_{2024}^g - \overline{C}_{2002}^g \right) \frac{w_{g2002} + w_{g2024}}{2} \\ \Delta\overline{C}_{\text{composition}}^g &= \left( w_{g2024} - w_{g2002} \right) \frac{\overline{C}_{2002}^g + \overline{C}_{2024}^g}{2} \end{aligned} \tag{3}$$

The second, and central, strategy analyzes in greater detail, and without requiring non-overlapping groups, the gaps in the cesarean rate between specific years using the Oaxaca–Blinder (OB) decomposition.[39–40] This technique separates the total variation in the cesarean rate into two components: (i) the part explained by changes in observable characteristics of women and care contexts (composition) and (ii) the unexplained part, associated with changes in the coefficients or returns to those characteristics (provider behavior or clinical practice).

The probability of cesarean ($C_{it}=1$) for woman *i* in year *t* is modeled as:

$$P(C_{it} = 1 \mid X_{it}) = F(X_{it}\beta_t) = \frac{e^{X_{it}\beta_t}}{1 + e^{X_{it}\beta_t}}, \tag{4}$$

where $X_{it}$ is the vector of observable characteristics (maternal, medical-obstetric, and institutional), $\beta_t$ the associated coefficients, and $F(\cdot)$ the cumulative distribution function of the standard logistic distribution. We define the average cesarean rate in year *t* as:

$$\overline{C}_t = \frac{1}{N_t} \sum_{i=1}^{N_t} P(C_{it} = 1 \mid X_{it}) \tag{5}$$

The change in the cesarean rate between 2002 and 2024 ($\Delta\overline{C}$) can then be decomposed as:

$$\overline{C}_{2024} - \overline{C}_{2002} = \Delta\overline{C} = \frac{1}{N_{2024}} \sum_{i=1}^{N_{2024}} F\left( X_{i2024}\beta_{2024} \right) - \frac{1}{N_{2024}} \sum_{i=1}^{N_{2002}} F\left( X_{i2002}\beta_{2002} \right), \tag{6}$$

where $N_t$ is the number of births in year *t*. The change in the cesarean section rate can be decomposed as follows:

$$\Delta\overline{C} = \Delta\overline{C}_{\Delta X} + \Delta\overline{C}_{\Delta \mathrm{B}}, \tag{7}$$

where $\Delta\overline{C}_{\Delta X}$ and $\Delta\overline{C}_{\Delta\beta}$ represent the change in the cesarean section rate associated with changes in observable characteristics (differences in the characteristics of women and hospitals, i.e., compositional changes) and with changes in the coefficients (also referred to as the unexplained component, which captures variations in cesarean-specific rates conditional on a set of observable characteristics), respectively. These terms are computed as follows:

$$
\begin{aligned}
\Delta \overline{C}_{\Delta X} &= \frac{1}{N_{2024}} \sum_{i=1}^{N_{2024}} F\left(X_{i2024}\beta_{2002}\right) - \frac{1}{N_{2002}} \sum_{i=1}^{N_{2002}} F\left(X_{i2002}\beta_{2002}\right) = \sum_{j=1}^{K} \Delta \overline{C}_{\Delta X}^{j} \\
\Delta \overline{C}_{\Delta \beta} &= \frac{1}{N_{2024}} \sum_{i=1}^{N_{2024}} F\left(X_{i2024}\beta_{2024}\right) - \frac{1}{N_{2024}} \sum_{i=1}^{N_{2022}} F\left(X_{i2024}\beta_{2002}\right),
\end{aligned}
\tag{8}
$$

where $\Delta \overline{C}_{\Delta X}^{j}$ denotes the share of the change associated with coefficients attributable to regressor j, which can be computed as follows[41]:

$$
\Delta \overline{C}_{\Delta X}^{j} = \frac{\left(\overline{X}_{2024}^{j} - \overline{X}_{2002}^{j}\right)\beta_{2002}^{j}}{\left(\overline{X}_{2024} - \overline{X}_{2002}\right)\beta_{2002}} \Delta \overline{C}_{\Delta X},
\tag{9}
$$

where $\overline{X}_t$, $\overline{X}_t^{j}$ and $\beta_t^{j}$ represent, respectively, the row vector containing the means of all covariates in year t, the mean of covariate j in year t, and the coefficient associated with variable j in year t. Since categorical variables are represented by sets of dummy variables, the individual contributions depend on the choice of the reference category. This is the well-known normalization problem,[42] which implies that the joint contributions of each block of binary variables should be interpreted, as their sum is invariant to the choice of the reference category.

The decomposition of the unexplained component is problematic, as it raises serious interpretation issues. First, it captures changes in both coefficients and unobserved endowments and is more vulnerable to model misspecification than the explained component, since it refers to differences in estimated coefficients.

Second, while continuous variables are straightforward, the contribution of each categorical variable (entered via dummies) to the unexplained component depends on the choice of reference category. Yun[43] proposes a normalization that expresses coefficients as deviations from the weighted mean across categories, but under this approach only the total contribution of the variable, not of each individual category, is directly interpretable. Furthermore, Fortin et al.[42] point out that, although normalization makes the contribution of each variable invariant to the choice of the reference category, the normalization procedure itself remains discretionary.

Third, the contribution of a categorical variable to the unexplained component reflects only relative changes between categories; changes common to all categories in the same direction are absorbed by the intercept. This can produce counterintuitive results: if cesarean rates increase across all categories of a variable, that variable’s contribution may appear negative if the gap between categories narrows. Variables with rare categories (e.g., multiple pregnancies, eclampsia) are especially problematic, as small coefficient changes can translate into disproportionately large contributions that dominate the unexplained component. Such results are more likely methodological artifacts than genuine evidence of structural change. For these reasons, we do not decompose the individual contributions of variables within the unexplained component.

Although causal relationships cannot be established directly, examining the temporal evolution of the explained and unexplained components is informative. Several policy milestones occurred during specific years: the health-sector reform initiated in 2007, the shift in clinical guidelines for breech presentation from 2001 onward, updates to clinical protocols, the passage of laws on sexual and reproductive health, abortion, and assisted reproduction, and demographic changes associated with rising age at first birth and the sharp fertility decline beginning in 2016.

For this reason, in addition to presenting results for the full period (2002–2024), we report results for the post-reform period (2008–2024), the period of sharpest fertility decline (2015–2024), and the pre- and post-COVID-19 pandemic period (2019–2022).

During the preparation of this manuscript, the authors first drafted the text in Spanish and subsequently used ChatGPT (OpenAI) to assist with its translation into English and to improve language clarity, readability and consistency. The authors reviewed and edited the resulting text and take full responsibility for the content of the manuscript.

## 5. Results

As Figure 1 shows, a sustained and pronounced upward trend in the cesarean rate is observed between 2002 and 2024, in both the public and private sectors, with an aggregate increase of 32.2 percentage points (from 24.3% to 56.5%). Planned cesareans (without labor) account for the bulk of this increase.

Table 2 displays the distribution of births by Robson group for the main period, the group-specific cesarean rates, and the results of the Kitagawa decomposition. This method reveals that roughly half of the increase in the cesarean rate is attributable to changes in the composition of births according to the Robson classification, with a similar share attributable to group-specific cesarean rates. Groups 2 and 5 emerge as the main drivers, reflecting the sharp rise in planned cesareans and inductions—as we show in greater detail in our analysis of planned versus emergency cesareans—and the quasi-mechanical effect of prior cesareans on the mode of delivery in subsequent births.

Table 3 presents descriptive statistics on the composition of births between 2002 and 2024 used in the OB decomposition, capturing changes in the obstetric and sociodemographic profile of women giving birth in Uruguay. Mean maternal age at delivery rose from 26.2 to 28.9 years, reflecting the postponement of motherhood. Maternal education also increased markedly, from 8.6 to 11.6 years of schooling on average, consistent with gains in women’s human capital. The share of nulliparous women rose from 37.5% to 50.3%, reflecting falling fertility and delayed first births.

On the clinical side, the preterm birth rate remained stable (around 9%), while multiple pregnancies and hypertensive disorders increased slightly, plausibly linked to changes in maternal age and reproductive technologies. The share of women with a prior cesarean rose from 14.1% to 22.2%, indicating a quasi-mechanical cumulative effect (since the probability of cesarean conditional on a prior cesarean is very high) on the overall cesarean rate. Regarding system organization, a significant shift occurred in institutional distribution: the share of births in the private sector rose from 33.9% to 72.7%, consistent with the expansion of FONASA coverage and increased IAMC affiliation following the SNIS reform.

As the descriptive statistics in Table 4 show, cesarean rates increased systematically between 2002 and 2024 across nearly all subgroups, confirming that the rise is a cross-cutting phenomenon that transcends age, education, and sector of care. The probability of cesarean increases with maternal age: among women under 20, it rose from 17.2% to 43.6%; among those over 35, from 33.2% to 67.1%. It also increases with education, although the gradient is less steep, suggesting that higher education does not necessarily protect against intervention. The gap between nulliparous and multiparous women persists but narrows, indicating an expansion of both primary and repeat cesareans. Higher-risk pregnancies (preterm, multiple, breech) also show increases over the period, as do pregnancies of women without evident clinical risk factors. By sector, the cesarean rate is higher in the private sector, with an absolute gap of roughly 26 percentage points that persists over the period. In relative terms, however, the gap narrows: in 2002 the private-sector rate exceeded the public-sector rate by 79%, whereas in 2024 it was only 36% higher. Table A1 in the Appendix reports the logistic regression results used in the OB decomposition, corroborating the patterns in the descriptive statistics.

Table 5 presents the results of the OB decomposition, which separates the share of the cesarean rate increase between subperiods attributable to explained versus unexplained changes in observable birth characteristics. The explained component accounts for approximately half of the total gap across the periods analyzed. We exclude 2020 and 2021 from the comparison, as the COVID-19 pandemic triggered organizational changes (protocols to reduce hospital stay, curtailment of prolonged inductions, restrictions on accompaniment, staffing shortages) that in several countries were associated with increased planned cesareans to shorten delivery times and reduce staff exposure. This could inflate the unexplained component due to organizational decisions rather than clinical risk.

The comparison of 2019 versus 2022 aims to capture a pre-pandemic year against a post-pandemic year that may reflect which transitional organizational adaptations during COVID-19 became permanent practice changes under new standards. The unexplained component is larger here (nearly 70%), reinforcing the conclusion that recent growth is driven primarily by changes in clinical and organizational practice within comparable groups.

Examining the explained component for 2002–2024, maternal socioeconomic factors - especially age and education- show clear and consistent patterns. Maternal age contributes 2.5 percentage points (16%) with a positive and highly significant effect on the cesarean increase, reflecting the postponement of motherhood toward ages associated with higher clinical risk and greater probability of cesarean. Education, by contrast, has a negative and statistically significant coefficient, partially moderating the overall growth of cesareans.

Among obstetric factors, prior cesarean history is the single most important determinant, contributing 28% of the explained component (4.4 percentage points), followed by multiparity at 25%.

Regarding institutional factors, the private sector exerted a positive and significant effect on the cesarean increase, accounting for 22% of the explained component. This pattern is also observed for 2008–2024, the post-reform period during which FONASA coverage expanded and users shifted to the private sector (2.5 percentage points).

Given the prominent role of the rise in planned cesareans, we replicate the analysis with planned cesarean as the event of interest (versus all other deliveries). The results, presented in Table 6, are consistent with the main analysis, assigning important roles to prior cesarean history, the shift of users to the private sector, maternal age, and multiparity.

As a robustness check, we restrict the sample to pregnancies with spontaneous or induced onset of labor (excluding planned cesareans) and include type of labor onset as a control variable. Table A2 in the Appendix reports the decomposition results for this subsample. For 2002–2024, the findings replicate the pattern of the full sample: a substantial fraction of the cesarean rate increase is explained by compositional changes (with maternal age, multiparity, and health sector playing leading roles), but the unexplained component retains a similar or greater weight. The increase in labor inductions appears to play a fundamental role in the rise of non-emergency cesareans (4 percentage points).

## 6. Discussion

Our results show that roughly half of the increase in the cesarean rate between 2002 and 2024 is not explained by observable maternal or pregnancy characteristics. This unexplained component, associated with changes in coefficients, is consistent with transformations in clinical practice, institutional incentives and styles of care that are not captured by observed maternal and obstetric characteristics. Maternal and obstetric composition—age, parity, education and prior cesarean history—contributes substantially to the historical increase but loses explanatory power in recent years, indicating the need to intervene more directly on obstetric practice, particularly primary cesareans and labor inductions. Over the long run, the accumulation of prior cesareans perpetuates the upward trend, reinforcing the idea that preventing the first cesarean should be a structural objective. International reviews and consensus statements agree that the safe reduction of primary cesareans offers the greatest potential for improvement without compromising maternal-neonatal safety.[44,45] The declining importance of the private sector as an explanatory factor indicates that the recent increase transcends institutional boundaries and has become a cross-cutting phenomenon within the SNIS, where the public sector is not immune to the sustained growth of surgical interventions.

From a health-policy perspective, our findings provide concrete tools for designing performance targets and incentives within the SNIS. First, risk-adjusted process and outcome targets appear more feasible than uniform percentage caps or across-the-board cesarean rate reductions that could compromise maternal-neonatal safety.

Second, the Robson classification should be institutionalized for the monitoring and continuous improvement of obstetric practice. A notable opportunity lies in the ongoing enhancements to the SIP, in particular, the prospect of real-time data recording. This would enable automatic validation checks, alerts, and dynamic dashboards that detect early deviations, such as rises in primary cesareans in Robson Groups 1 and 2 or declines in vaginal birth after cesarean (Group 5). Deploying these tools should be accompanied by training, technical supervision, and standardized protocols to ensure data quality and confidentiality.

Third, strengthening the obstetric care model represents one of the most cost-effective strategies for reducing unnecessary cesareans without compromising maternal-neonatal safety. Promoting midwifery-led care, continuous support during labor,[46] and rational use of induction are priority action areas.[47] International evidence shows that midwifery-led models of care significantly reduce medical interventions, including cesareans and episiotomies, improve user satisfaction, and do not increase adverse events.[48] These outcomes are explained by greater continuity of care, the promotion of physiological birth, and more effective communication between the healthcare team and the pregnant woman.

For Uruguay, strengthening this model requires consolidating integrated obstetric and midwifery teams across all levels of care, updating induction and labor management protocols in line with available evidence, and incorporating clinical audit mechanisms that ensure shared decision-making and a second opinion for primary cesareans. Strengthening continuing education in good care practices, improving midwives’ working conditions and coverage, and ensuring their active participation in institutional protocol development are also desirable.

These actions, combined with SIP-based monitoring and the Robson classification, would align clinical practice with the principles of safety, quality, and humanization of birth promoted by the SNIS.[49]

## 7. Conclusion

Our findings confirm that the sustained increase in Uruguay’s cesarean rate between 2002 and 2024, amounting to nearly 30 percentage points and far exceeding WHO recommendations, reflects a complex phenomenon in which changes in the sociodemographic and obstetric composition of mothers explain only part of the observed growth. The Kitagawa and Oaxaca–Blinder decompositions show that, while rising maternal age and prior cesarean history have contributed significantly to the increase, the weight of the unexplained component points to deep-seated transformations in clinical practice and the organization of care. This finding underscores the need to address the institutional and professional determinants that sustain the extended use of cesarean delivery, especially planned cesareans, and to promote strategies aimed at preventing primary cesareans and calibrating obstetric interventions under a framework of safety, quality, and respect for reproductive rights.

This study has several limitations. First, changes in the quality and consistency of SIP records, linked to its evolving mandatory status and technological upgrades, may affect comparability over time. Second, some relevant variables, such as maternal preferences, availability of accompaniment, or the model of obstetric care, are not recorded. Third, although the cesarean increase is generalized, self-selection in provider choice by women may partially bias the results. Finally, coefficient changes should not be interpreted as causal relationships; they indicate that the associations between maternal characteristics and the probability of cesarean have shifted over time. In sum, reducing cesarean rates in Uruguay requires an integrated approach centered on clinical practice, grounded in evidence, with strong indicators and continuous-feedback mechanisms that align institutional incentives with the quality and safety of perinatal care.

*Figure 1*. Cesarean section rate by health sector and type

*(a)* By health sector

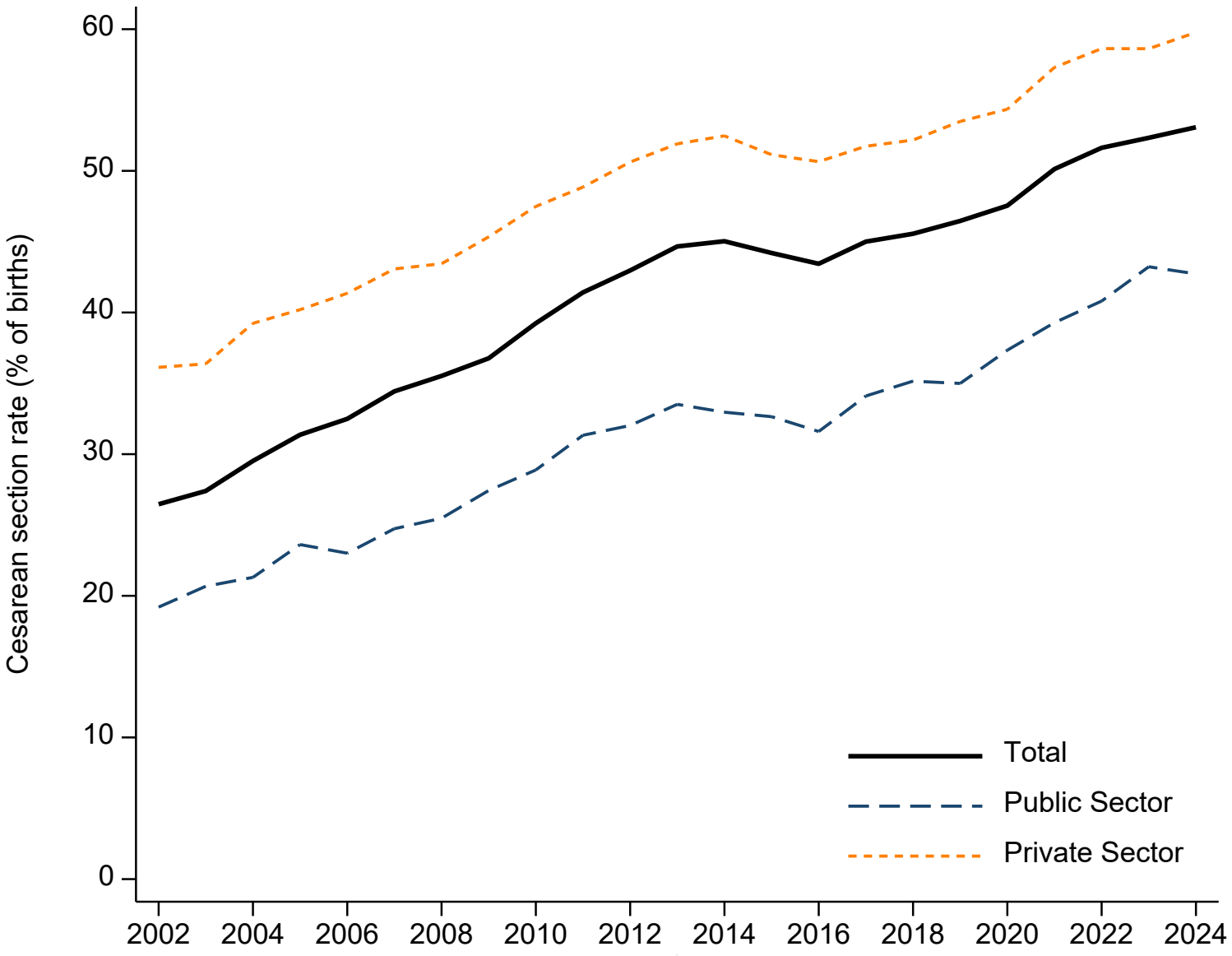

*(b)* By type

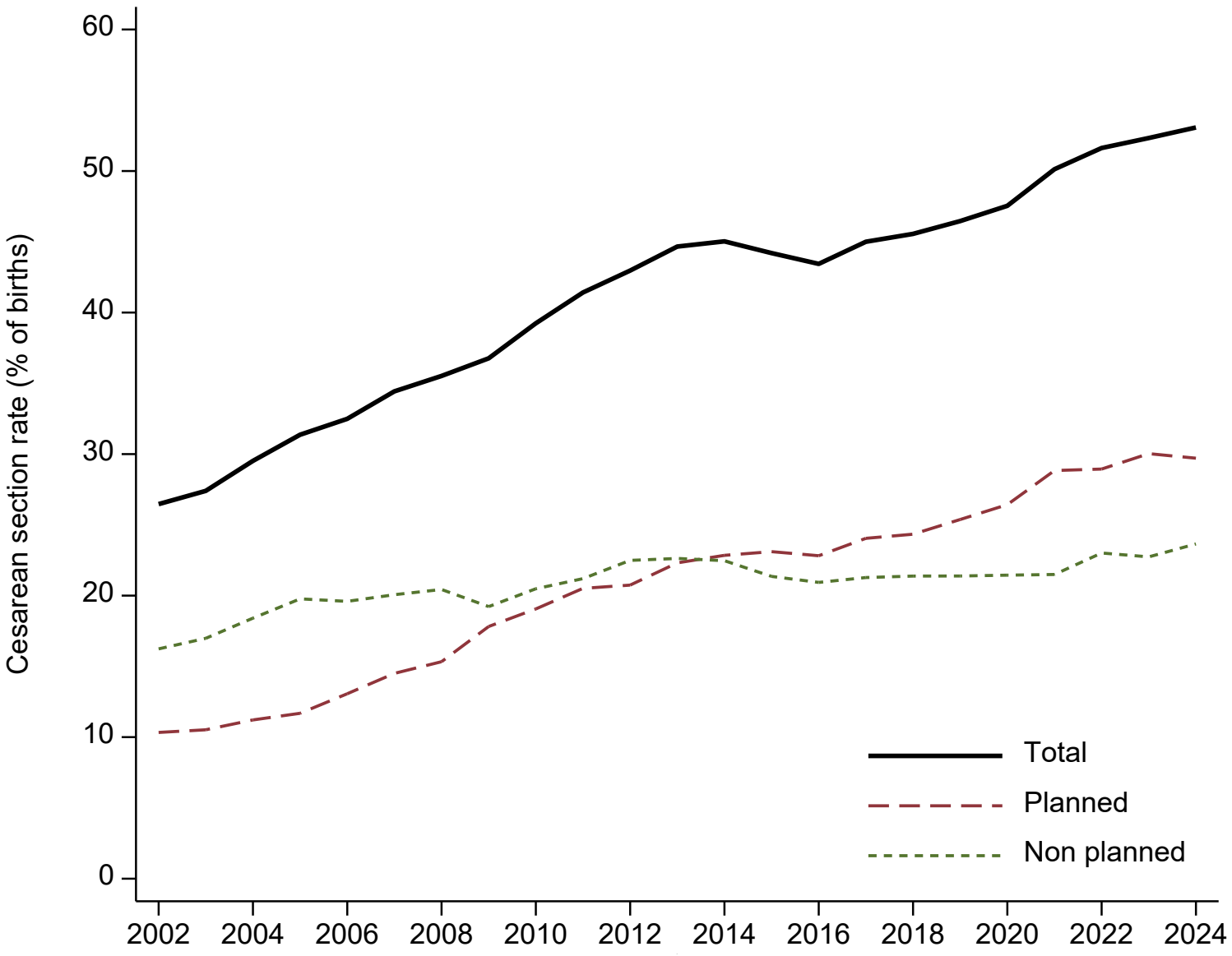

*Source:* Authors' calculations from MSP.[11]

*Table 1.* Robson Classification

| Group | Women included in the group |
| --- | --- |
| 1 | Nulliparous women with a single fetus in cephalic presentation, at 37 weeks’ gestation or more, who have gone into labor spontaneously. |
| 2 | Nulliparous women with a single fetus in cephalic presentation, at 37 weeks’ gestation or more, who have undergone induction of labor (2a) or elective cesarean section before the onset of labor (2b). |
| 3 | Multiparous women without a previous cesarean section, with a single fetus in cephalic presentation, at 37 weeks’ gestation or more, who have gone into labor spontaneously. |
| 4 | Multiparous women without a previous cesarean section, with a single fetus in cephalic presentation, at 37 weeks’ gestation or more, who have undergone induction of labor or elective cesarean section before the onset of labor. |
| 5 | Multiparous women with at least one previous cesarean section, with a single fetus in cephalic presentation, at 37 weeks’ gestation or more. |
| 6 | Nulliparous women with a single fetus in breech presentation. |
| 7 | Multiparous women with a single fetus in breech presentation, including those with a previous cesarean section. |
| 8 | All women with multiple pregnancies, including those with a previous cesarean section. |
| 9 | All women with a single fetus in transverse or oblique lie, including those with a previous cesarean section. |
| 10 | All women with a single fetus in cephalic presentation at less than 37 weeks’ gestation, including those with a previous cesarean section. |

*Source:* Adapted from Robson.[17]

*Table 2.* Kitagawa decomposition of the change in the cesarean rate (2002–2024)

| Robson Group | Group share 2002 (%) | C-section rate 2002 (%) | Group share 2024 (%) | C-section rate 2024 (%) | Composition (percentage points) | Rate (percentage points) | Total (percentage points) |
| --- | --- | --- | --- | --- | --- | --- | --- |
| 1 | 26.6 | 21.7 | 20.6 | 32.6 | −1.6 | 2.6 | 0.9 |
| 2 | 7.2 | 60.9 | 21.0 | 74.1 | 9.3 | 1.9 | 11.2 |
| 3 | 38.0 | 4.7 | 16.0 | 8.6 | −1.5 | 1.1 | −0.4 |
| 4 | 5.7 | 31.5 | 9.9 | 43.2 | 1.6 | 0.9 | 2.5 |
| 5 | 9.7 | 55.1 | 18.3 | 82.4 | 6.0 | 3.8 | 9.8 |
| 6 | 1.5 | 87.8 | 2.1 | 97.3 | 0.6 | 0.2 | 0.8 |
| 7 | 1.9 | 77.7 | 1.4 | 98.0 | −0.4 | 0.3 | −0.1 |
| 8 | 2.0 | 80.5 | 2.9 | 96.8 | 0.8 | 0.4 | 1.2 |
| 9 | 0.3 | 87.3 | 0.3 | 93.3 | 0.0 | 0.0 | 0.0 |
| 10 | 7.2 | 34.8 | 7.4 | 58.2 | 0.1 | 1.7 | 1.8 |
| Total | 100.0 | 26.2 | 100.0 | 53.9 | 14.8 | 12.8 | 27.7 |

*Notes:* Decomposition computed over maximum total births (63,825) without excluding observations with missing values in variables used in subsequent analyses. Group shares and group-specific cesarean rates are expressed as percentages. Kitagawa contributions are expressed in percentage points.

*Source:* Authors’ calculations based on MSP data.[11]

*Table 3.* Descriptive statistics (I): sample composition

| | 2002 | | 2024 | |
|---|---|---|---|---|
| | Mean | Standard deviation | Mean | Standard deviation |
| Mode of delivery | | | | |
| Vaginal | 0.757 | | 0.435 | |
| Cesarean | 0.243 | | 0.565 | |
| Maternal age | 26.206 | 6.517 | 28.892 | 6.360 |
| Marital status | | | | |
| Single | 0.201 | | 0.203 | |
| Married/cohabiting | 0.799 | | 0.797 | |
| Maternal education (years) | 8.602 | 3.299 | 11.576 | 3.456 |
| Parity | | | | |
| Nulliparous | 0.375 | | 0.503 | |
| Multiparous | 0.625 | | 0.497 | |
| Preterm birth | | | | |
| Not preterm | 0.916 | | 0.904 | |
| Preterm | 0.084 | | 0.096 | |
| Prior cesarean | | | | |
| No prior cesarean | 0.859 | | 0.778 | |
| Prior cesarean | 0.141 | | 0.222 | |
| Fetal presentation | | | | |
| Cephalic | 0.958 | | 0.953 | |
| Breech | 0.038 | | 0.042 | |
| Transverse | 0.004 | | 0.004 | |
| Multiple pregnancy | | | | |
| Singleton | 0.983 | | 0.974 | |
| Multiple | 0.017 | | 0.026 | |
| Hypertensive disorders | | | | |
| Preeclampsia | 0.033 | | 0.039 | |
| Eclampsia | 0.001 | | 0.002 | |
| Hypertension | 0.021 | | 0.126 | |
| Placental conditions | | | | |
| Placenta previa | 0.005 | | 0.005 | |
| Placental abruption | 0.002 | | 0.005 | |
| Onset of labor | | | | |
| Spontaneous | 0.800 | | 0.450 | |
| Induced | 0.105 | | 0.242 | |
| Planned cesarean | 0.095 | | 0.309 | |
| Health sector | | | | |
| Public | 0.661 | | 0.273 | |
| Private | 0.339 | | 0.727 | |
| Department | | | | |
| Artigas | 0.015 | | 0.028 | |
| Canelones | 0.055 | | 0.044 | |
| Cerro Largo | 0.022 | | 0.009 | |
| Colonia | 0.027 | | 0.031 | |
| Durazno | 0.006 | | 0.021 | |
| Flores | 0.007 | | 0.008 | |
| Florida | 0.027 | | 0.009 | |
| Lavalleja | 0.010 | | 0.015 | |
| Maldonado | 0.030 | | 0.065 | |
| Montevideo | 0.610 | | 0.502 | |
| Paysandú | 0.016 | | 0.042 | |
| Río Negro | 0.008 | | 0.021 | |
| Rivera | 0.025 | | 0.047 | |
| Rocha | 0.019 | | 0.021 | |
| Salto | 0.018 | | 0.037 | |
| San José | 0.012 | | 0.020 | |
| Soriano | 0.031 | | 0.033 | |
| Tacuarembó | 0.039 | | 0.036 | |
| Treinta y Tres | 0.025 | | 0.012 | |
| No. of observations | 29,559 | | 18,812 | |

*Note:* Hypertensive disorders and placental conditions are not mutually exclusive.
*Source:* Authors’ calculations based on MSP data.[11]

*Table 4.* Descriptive statistics (II): cesarean rates by subgroup

| | 2002 | 2024 |
|---|---|---|
| Maternal age | | |
| Under 20 | 0.172 | 0.436 |
| 20–24 | 0.187 | 0.483 |
| 25–29 | 0.254 | 0.549 |
| 30–34 | 0.318 | 0.594 |
| 35 and over | 0.332 | 0.671 |
| Marital status | | |
| Single | 0.207 | 0.506 |
| Married/cohabiting | 0.252 | 0.580 |
| Maternal education (years) | | |
| 6 or less years | 0.193 | 0.473 |
| 7–9 years | 0.218 | 0.510 |
| 10–12 years | 0.296 | 0.566 |
| More than 12 years | 0.382 | 0.630 |
| Parity | | |
| Nulliparous | 0.314 | 0.590 |
| Multiparous | 0.201 | 0.540 |
| Preterm birth | | |
| Not preterm | 0.226 | 0.550 |
| Preterm | 0.425 | 0.708 |
| Prior cesarean | | |
| No prior cesarean | 0.184 | 0.482 |
| Prior cesarean | 0.603 | 0.859 |
| Fetal presentation | | |
| Cephalic | 0.217 | 0.545 |
| Breech | 0.825 | 0.985 |
| Transverse | 0.903 | 0.939 |
| Multiple pregnancy | | |
| Singleton | 0.234 | 0.554 |
| Multiple | 0.792 | 0.972 |
| Hypertensive disorders | | |
| Preeclampsia | 0.584 | 0.763 |
| Eclampsia | 0.769 | 0.966 |
| Hypertension | 0.475 | 0.762 |
| Placental conditions | | |
| Placenta previa | 0.955 | 0.907 |
| Placental abruption | 0.942 | 0.978 |
| Onset of labor | | |
| Spontaneous | 0.151 | 0.298 |
| Induced | 0.260 | 0.507 |
| Planned cesarean | 1.000 | 1.000 |
| Health sector | | |
| Public | 0.192 | 0.453 |
| Private | 0.344 | 0.608 |
| Department | | |
| Artigas | 0.100 | 0.573 |
| Canelones | 0.255 | 0.606 |
| Cerro Largo | 0.112 | 0.625 |
| Colonia | 0.220 | 0.642 |
| Durazno | 0.062 | 0.451 |
| Flores | 0.224 | 0.465 |
| Florida | 0.169 | 0.541 |
| Lavalleja | 0.354 | 0.535 |
| Maldonado | 0.267 | 0.595 |
| Montevideo | 0.271 | 0.593 |
| Paysandú | 0.165 | 0.429 |
| Río Negro | 0.152 | 0.495 |
| Rivera | 0.190 | 0.511 |
| Rocha | 0.161 | 0.484 |
| Salto | 0.168 | 0.557 |
| San José | 0.207 | 0.508 |
| Soriano | 0.195 | 0.414 |
| Tacuarembó | 0.213 | 0.610 |
| Treinta y Tres | 0.196 | 0.506 |

*Note:* Hypertensive disorders and placental conditions are not mutually exclusive.
*Source:* Authors’ calculations from MSP data.[11]

*Table 5*. Oaxaca–Blinder decomposition of cesarean differences across periods

| | 2002–2024 | | 2008–2024 | | 2015–2024 | | 2019–2022 | |
|---|---|---|---|---|---|---|---|---|
| | Coefficient | Standard error | Coefficient | Standard error | Coefficient | Standard error | Coefficient | Standard error |
| Total (initial year) | 0.243 *** | (0.002) | 0.331 *** | (0.003) | 0.462 *** | (0.003) | 0.475 *** | (0.003) |
| Total (final year) | 0.565 *** | (0.004) | 0.565 *** | (0.004) | 0.565 *** | (0.004) | 0.529 *** | (0.003) |
| Difference (final − initial) | 0.322 *** | (0.004) | 0.234 *** | (0.005) | 0.103 *** | (0.005) | 0.055 *** | (0.004) |
| Unexplained component | 0.168 *** | (0.005) | 0.120 *** | (0.005) | 0.046 *** | (0.004) | 0.038 *** | (0.004) |
| Explained component | 0.154 *** | (0.005) | 0.114 *** | (0.005) | 0.058 *** | (0.003) | 0.017 *** | (0.003) |
| Age | 0.025 *** | (0.002) | 0.022 *** | (0.002) | 0.014 *** | (0.001) | 0.007 *** | (0.001) |
| Marital status | 0.000 | (0.000) | 0.000 | (0.000) | -0.001 * | (0.000) | 0.000 | (0.000) |
| Education | −0.014 *** | (0.004) | −0.012 *** | (0.003) | -0.005 *** | (0.001) | −0.003 *** | (0.001) |
| Multiparity | 0.038 *** | (0.002) | 0.025 *** | (0.002) | 0.015 *** | (0.001) | 0.003 ** | (0.001) |
| Preterm | 0.000 | (0.000) | 0.000 | (0.000) | 0.000 | (0.000) | 0.000 | (0.000) |
| Prior cesarean | 0.044 *** | (0.002) | 0.036 *** | (0.002) | 0.011 *** | (0.002) | 0.006 *** | (0.002) |
| Cephalic presentation | 0.004 ** | (0.002) | 0.003 * | (0.002) | 0.005 *** | (0.001) | 0.000 | (0.001) |
| Multiple birth | 0.006 *** | (0.000) | 0.002 ** | (0.001) | 0.001 | (0.001) | 0.000 | (0.001) |
| Preeclampsia | 0.000 | (0.000) | 0.000 | (0.000) | 0.000 | (0.000) | 0.001 ** | (0.000) |
| Eclampsia | 0.000 | (0.000) | 0.000 | (0.000) | 0.000 | (0.000) | 0.000 | (0.000) |
| Hypertension | 0.019 *** | (0.001) | 0.018 *** | (0.001) | 0.018 *** | (0.001) | 0.001 *** | (0.000) |
| Placental abruption | 0.000 | (0.000) | −0.001 | (0.001) | 0.000 | (0.000) | 0.000 | (0.000) |
| Placenta previa | 0.001 *** | (0.000) | 0.001 ** | (0.000) | 0.000 | (0.000) | −0.001 | (0.000) |
| Private sector | 0.035 *** | (0.003) | 0.025 *** | (0.002) | 0.000 | (0.000) | 0.001 ** | (0.001) |
| Department | −0.003 ** | (0.001) | −0.005 *** | (0.001) | 0.000 | (0.001) | 0.000 | (0.001) |
| | | | | | | | | |
| No. of observations (initial year) | 29,559 | | 18,355 | | 36,496 | | 29,536 | |
| No. of observations (final year) | 18,812 | | 18,812 | | 18,812 | | 23,608 | |
| No. of observations (total) | 48,371 | | 37,167 | | 55,308 | | 53,144 | |

*Note:* *** significant at 1%; ** significant at 5%; * significant at 10%. Delta-method standard errors are shown in parentheses.
*Source:* Authors’ calculations from MSP data.[11]

*Table 6*. Oaxaca–Blinder decomposition of planned cesarean differences across periods

| | 2002–2024 | | 2008–2024 | | 2015–2024 | | 2019–2022 | |
|---|---|---|---|---|---|---|---|---|
| | Coefficient | Standard error | Coefficient | Standard error | Coefficient | Standard error | Coefficient | Standard error |
| Total (initial year) | 0.095 *** | (0.002) | 0.141 *** | (0.002) | 0.239 *** | (0.002) | 0.255 *** | (0.002) |
| Total (final year) | 0.308 *** | (0.003) | 0.308 *** | (0.003) | 0.308 *** | (0.003) | 0.294 *** | (0.003) |
| Difference (final − initial) | 0.214 *** | (0.004) | 0.167 *** | (0.004) | 0.069 *** | (0.004) | 0.038 *** | (0.004) |
| Unexplained component | 0.127 *** | (0.004) | 0.099 *** | (0.004) | 0.031 *** | (0.004) | 0.027 *** | (0.003) |
| Explained component | 0.086 *** | (0.004) | 0.068 *** | (0.003) | 0.038 *** | (0.003) | 0.011 *** | (0.002) |
| Age | 0.015 *** | (0.002) | 0.013 *** | (0.002) | 0.009 *** | (0.001) | 0.004 *** | (0.001) |
| Marital status | 0.000 | (0.000) | −0.001 ** | (0.000) | −0.001 ** | (0.000) | 0.000 | (0.000) |
| Education | 0.000 | (0.003) | 0.000 | (0.003) | 0.000 | (0.001) | −0.001 | (0.000) |
| Multiparity | 0.010 *** | (0.001) | 0.007 *** | (0.001) | 0.004 *** | (0.001) | 0.001 ** | (0.001) |
| Preterm | 0.001 *** | (0.000) | 0.000 | (0.000) | 0.000 ** | (0.000) | 0.000 | (0.000) |
| Prior cesarean | 0.033 *** | (0.002) | 0.027 *** | (0.002) | 0.009 *** | (0.002) | 0.005 *** | (0.002) |
| Cephalic presentation | 0.002 ** | (0.001) | 0.002 ** | (0.001) | 0.003 *** | (0.001) | 0.000 | (0.001) |
| Multiple birth | 0.003 *** | (0.001) | 0.001 ** | (0.001) | 0.000 | (0.001) | 0.000 | (0.001) |
| Preeclampsia | 0.000 | (0.000) | 0.000 | (0.000) | 0.000 | (0.000) | 0.001 ** | (0.000) |
| Eclampsia | 0.000 | (0.000) | 0.000 | (0.000) | 0.000 | (0.000) | 0.000 | (0.000) |
| Hypertension | 0.013 *** | (0.001) | 0.012 *** | (0.001) | 0.013 *** | (0.001) | 0.001 *** | (0.000) |
| Placental abruption | 0.000 | (0.000) | 0.000 | (0.000) | 0.000 | (0.000) | 0.000 | (0.000) |
| Placenta previa | 0.001 *** | (0.000) | 0.000 ** | (0.000) | 0.000 | (0.000) | 0.000 | (0.000) |
| Private sector | 0.012 *** | (0.003) | 0.008 *** | (0.002) | 0.000 | (0.000) | 0.001 ** | (0.000) |
| Department | −0.004 *** | (0.001) | −0.002 | (0.001) | −0.001 | (0.001) | 0.000 | (0.001) |
| | | | | | | | | |
| No. of observations (initial year) | 29,559 | | 18,355 | | 36,496 | | 29,536 | |
| No. of observations (final year) | 18,812 | | 18,812 | | 18,812 | | 23,608 | |
| No. of observations (total) | 48,371 | | 37,167 | | 55,308 | | 53,144 | |

*Note:* *** significant at 1%; ** significant at 5%; * significant at 10%. Delta-method standard errors are shown in parentheses.
*Source:* Authors’ calculations from MSP data.[11]

# Appendix

*Table A1*. Average marginal effects from the *logit* models used in the Oaxaca–Blinder decomposition

| | 2002 | | 2024 | |
|---|---|---|---|---|
| | Coefficient | Standard error | Coefficient | Standard error |
| Maternal age | 0.006 *** | (0.000) | 0.009 *** | (0.001) |
| Married/cohabiting | 0.013 ** | (0.006) | -0.013 * | (0.008) |
| Maternal education (years) | 0.002 *** | (0.001) | -0.005 *** | (0.001) |
| Multiparous | 0.167 *** | (0.005) | 0.265 *** | (0.007) |
| Preterm birth | 0.042 *** | (0.009) | 0.009 | (0.013) |
| Prior cesarean | 0.419 *** | (0.008) | 0.455 *** | (0.006) |
| Breech | 0.538 *** | (0.014) | 0.430 *** | (0.007) |
| Transverse | 0.554 *** | (0.052) | 0.347 *** | (0.04) |
| Multiple pregnancy | 0.390 *** | (0.028) | 0.404 *** | (0.011) |
| Preeclampsia | 0.263 *** | (0.015) | 0.029 | (0.020) |
| Eclampsia | 0.459 *** | (0.091) | 0.316 *** | (0.091) |
| Hypertension | 0.127 *** | (0.017) | 0.163 *** | (0.011) |
| Placental abruption | 0.671 *** | (0.029) | 0.402 *** | (0.022) |
| Placenta previa | 0.685 *** | (0.038) | 0.302 *** | (0.043) |
| Private sector | 0.077 *** | (0.006) | 0.085 *** | (0.009) |
| Artigas | −0.116 *** | (0.017) | 0.050 *** | (0.019) |
| Canelones | −0.003 | (0.009) | 0.015 | (0.016) |
| Cerro Largo | −0.088 *** | (0.015) | 0.113 *** | (0.037) |
| Colonia | −0.042 *** | (0.012) | 0.055 *** | (0.018) |
| Durazno | −0.127 *** | (0.030) | -0.058 ** | (0.023) |
| Flores | 0.001 | (0.026) | -0.093 *** | (0.035) |
| Florida | −0.078 *** | (0.012) | -0.060 * | (0.032) |
| Lavalleja | −0.032 * | (0.019) | 0.011 | (0.027) |
| Maldonado | −0.012 | (0.012) | 0.002 | (0.013) |
| Paysandú | −0.047 *** | (0.016) | -0.080 *** | (0.015) |
| Río Negro | −0.047 * | (0.025) | 0.047 ** | (0.021) |
| Rivera | −0.053 *** | (0.013) | -0.006 | (0.015) |
| Rocha | −0.020 | (0.016) | -0.034 | (0.022) |
| Salto | −0.029 * | (0.016) | 0.018 | (0.018) |
| San José | −0.001 | (0.020) | -0.072 *** | (0.021) |
| Soriano | −0.041 *** | (0.012) | -0.079 *** | (0.017) |
| Tacuarembó | 0.010 | (0.012) | 0.112 *** | (0.017) |
| Treinta y Tres | −0.049 *** | (0.014) | 0.003 | (0.029) |
| | | | | |
| Pseudo−$R^2$ | 0.273 | | 0.228 | |
| Correct predictions (%) | | | | |
| Total | 82.8 | | 72.9 | |
| Vaginal deliveries | 44.9 | | 78.6 | |
| Cesarean deliveries | 74.5 | | 74.8 | |
| No. of observations (total) | 29,559 | | 18,812 | |
| Dependent variable mean | 0.243 | | 0.565 | |

*Notes:* *** significant at 1%; ** significant at 5%; * significant at 10%. Heteroskedasticity-robust standard errors are shown in parentheses. The reference category is an unmarried mother with a term birth, no previous cesarean section, cephalic presentation, a singleton pregnancy and delivery in the public sector in Montevideo. Both models include a constant.

*Source:* Authors’ calculations from MSP.[11]

*Table A2.* Results of the Oaxaca–Blinder decomposition of differences in unplanned cesareans across comparison periods (excluding planned cesareans)

| | 2002–2024 | | 2008–2024 | | 2015–2024 | | 2019–2022 | |
|---|---|---|---|---|---|---|---|---|
| | Coefficient | Standard error | Coefficient | Standard error | Coefficient | Standard error | Coefficient | Standard error |
| Total (initial year) | 0.164 *** | (0.002) | 0.221 *** | (0.003) | 0.293 *** | (0.003) | 0.294 *** | (0.003) |
| Total (final year) | 0.371 *** | (0.004) | 0.371 *** | (0.004) | 0.371 *** | (0.004) | 0.333 *** | (0.004) |
| Difference (final − initial) | 0.207 *** | (0.005) | 0.150 *** | (0.005) | 0.079 *** | (0.005) | 0.039 *** | (0.005) |
| Unexplained component | 0.075 *** | (0.005) | 0.045 *** | (0.005) | 0.022 *** | (0.005) | 0.026 *** | (0.004) |
| Explained component | 0.132 *** | (0.005) | 0.105 *** | (0.004) | 0.057 *** | (0.003) | 0.013 *** | (0.002) |
| Age | 0.015 *** | (0.002) | 0.014 *** | (0.002) | 0.011 *** | (0.001) | 0.005 *** | (0.001) |
| Marital status | 0.000 | (0.000) | 0.000 | (0.000) | 0.000 | (0.000) | 0.000 | (0.000) |
| Education | −0.014 *** | (0.004) | −0.013 *** | (0.003) | −0.006 *** | (0.002) | −0.003 *** | (0.001) |
| Multiparity | 0.056 *** | (0.002) | 0.044 *** | (0.002) | 0.025 *** | (0.002) | 0.007 *** | (0.002) |
| Preterm | 0.000 | (0.000) | 0.001 *** | (0.000) | 0.000 | (0.000) | 0.000 | (0.000) |
| Prior cesarean | 0.001 | (0.001) | 0.001 | (0.002) | 0.000 | (0.001) | −0.001 | (0.001) |
| Cephalic presentation | −0.008 *** | (0.001) | −0.007 *** | (0.001) | −0.001 * | (0.001) | −0.001 | (0.001) |
| Multiple birth | −0.002 *** | (0.001) | −0.004 *** | (0.001) | −0.002 *** | (0.001) | 0.000 | (0.001) |
| Preeclampsia | 0.000 | (0.000) | 0.000 | (0.000) | 0.000 | (0.000) | 0.000 | (0.000) |
| Eclampsia | 0.000 | (0.000) | 0.000 | (0.000) | 0.000 | (0.000) | 0.000 | (0.000) |
| Hypertension | 0.005 *** | (0.001) | 0.005 *** | (0.001) | 0.006 *** | (0.001) | 0.000 | (0.000) |
| Placental abruption | 0.000 | (0.000) | 0.000 | (0.001) | 0.001 * | (0.000) | 0.000 | (0.000) |
| Placenta previa | 0.000 | (0.000) | 0.000 | (0.000) | 0.000 | (0.000) | 0.000 | (0.000) |
| Labor induction | 0.040 *** | (0.002) | 0.038 *** | (0.002) | 0.021 *** | (0.001) | 0.005 *** | (0.001) |
| Private sector | 0.038 *** | (0.003) | 0.029 *** | (0.003) | 0.000 | (0.001) | 0.001 | (0.001) |
| Department | 0.000 | (0.002) | −0.003 * | (0.002) | 0.002 * | (0.001) | 0.001 | (0.001) |
| | | | | | | | | |
| No. of observations (initial year) | 26,756 | | 15,760 | | 27,766 | | 21,990 | |
| No. of observations (final year) | 13,009 | | 13,009 | | 13,009 | | 16,668 | |
| No. of observations (total) | 39,765 | | 28,769 | | 40,775 | | 38,658 | |

*Note:* *** significant at 1%; ** significant at 5%; * significant at 10%. Delta-method standard errors are shown in parentheses.

*Source:* Authors’ calculations from MSP.[11]